\documentclass[twocolumn,floatfix,%
 reprint,
 amsmath,amssymb,
 aps, prx, longbibliography
]{revtex4-2}

\usepackage{graphicx}
\usepackage{dcolumn}
\usepackage{bm}
\usepackage{braket}
\usepackage{mathtools}
\usepackage{booktabs}
\usepackage{verbatim}
\usepackage{siunitx}
\usepackage{xcolor}
\DeclarePairedDelimiter\abs{\lvert}{\rvert}%
\usepackage[T1]{fontenc}
\usepackage[utf8]{inputenc}

\newcommand{\APBC}[1]{APBC\ensuremath{_{#1}}}

\begin{document}

\title{\textbf{Toward the thermodynamic limit with twist-conditioned neural network backflow}}

\author{Kieran Loehr}
 \email{Contact author: kloehr@illinois.edu}
\author{Bryan K. Clark}%
\affiliation{%
  The Anthony J. Leggett Institute for Condensed Matter Theory and IQUIST and NCSA Center for Artificial Intelligence Innovation and Department of Physics, University of Illinois at Urbana-Champaign, IL 61801, USA
}%

\date{December 16, 2026}

\begin{abstract}
A core challenge in simulating quantum many-body systems is accurately approaching observables at large system size.  Two approaches to accomplish this are to minimize finite-size effects using twist-averaged boundary conditions (TABC) and to simulate large systems at high accuracy and limited computational complexity. Amongst the most accurate approaches to such simulations is the variational approach, but TABC typically requires a separate costly optimization per boundary twist.
We introduce twist-conditioned neural network backflow (TC-NNBF) for lattice models, a fermionic wavefunction which simultaneously represents the state at all twists.  We also develop a technique which takes TC-NNBF on small lattices and, without optimization, gives energetically competitive TC-NNBF at larger system sizes. For the hole-doped Hubbard model on an $8\times8$ lattice, we find that our TC-NNBF is accurate at every twist, with energies comparable to networks optimized separately at individual twists. This single network then gives twist-averaged observables directly.  When tiled to larger lattices,
these tiled states have lower energies at periodic boundaries than state-of-the-art unprojected neural network backflow states optimized on those lattices. Measuring the twist-averaged observables of the tiled states, we find that they have spin stripes that persist into the thermodynamic limit but no long-range $d$-wave pairing.
\end{abstract}

\maketitle

\section{\label{sec:introduction}Introduction}

Numerical studies of strongly correlated electrons on finite lattices can provide conclusions about the bulk, but these conclusions often depend sensitively on the system size and how the boundary is treated. The most reliable way to control these finite-size effects is to simulate a sequence of increasingly large lattices and extrapolate observables to the thermodynamic limit (TDL) \cite{HubbReviewComputational,Xu2024}. A second way to control finite-size effects is to introduce a boundary twist, $\bm{\theta}$, which adds a phase to an electron when it winds around the lattice. Twist-averaged boundary conditions (TABC) \cite{Poilblanc1991,Gros1992,LinZongCeperley2001} average over all possible values of $\bm{\theta}$ and remove most of the one-body finite-size error. For this reason, twist-averaged observables typically extrapolate to the TDL faster than those at periodic boundary conditions (PBC) or any other fixed twist \cite{LinZongCeperley2001,QinShiZhang2016}.

Neural quantum states (NQS) \cite{OriginalNQS}, and for fermions in particular neural network backflow (NNBF) \cite{OriginalNNBF,ZejunHFDS,LoehrClark2025} and related architectures \cite{OriginalHFDS,HFPS,TransformerBF,GuACE2026}, are now among the most accurate variational methods for strongly correlated lattice fermions \cite{VariationalBenchmarks,Viteritti2026,RendeSBP2026,Roth2025SC,Chen2026}. Recent calculations have reached lattices of up to $32\times32$ sites \cite{GuACE2026,RendeSBP2026,Chen2026}, but each larger lattice comes at a large GPU cost, for example about 2000 GPU hours for one state on a $24\times24$ lattice \cite{RendeSBP2026}. Additionally, all of these calculations have only been carried out at periodic boundaries, because a twist average over $N_\theta$ twists would require $N_\theta$ independent optimizations, multiplying the cost by $N_\theta$. Neural network studies that need many twists, for example to follow flux insertion, likewise optimize a wavefunction at each one \cite{ChenChargePumping2026}.

In this work we introduce twist-conditioned neural network backflow (TC-NNBF), a single wavefunction $\psi(\mathbf{n};\bm{\theta})$ that takes the twist as an input and approximates the ground state at every twist (Sec.~\ref{sec:methods}). In our implementation, the twist enters through feature-wise linear modulation (FiLM) of the hidden layers of the network \cite{FiLM}, and the network is trained on twists drawn at random. Related conditioned networks have been trained across Hamiltonian parameters for quantum many-body wavefunctions \cite{RendeFoundation2025,Zaklama2025,Zeng2024} and across twists for continuum electrons in solids \cite{Gerard2024}. Once trained, a TC-NNBF can be evaluated at any twist with no further optimization. Twist-averaged observables then cost only their measurement, and because each twist shifts the allowed crystal momenta, the same network gives the momentum distribution on a grid much finer than that of the lattice (Sec.~\ref{subsec:observables}). We then introduce a tiling construction that turns a TC-NNBF trained on an $L\times L$ lattice into a TC-NNBF on any $m_xL\times m_yL$ lattice, with no additional optimization (Sec.~\ref{subsec:tiling}).

We apply these methods to the hole-doped $t'$ Hubbard model at the widely studied point $t'=-0.2t$, $U=8t$ and $1/8$ hole doping, reporting the first twist-averaged observables from a neural quantum state of the Hubbard model and comparing results at periodic boundary conditions with recent results at the same parameters (Sec.~\ref{subsec:model}). We train a TC-NNBF on an $8\times8$ lattice, and find it has highly accurate energies across the twist torus, comparable to the energies of NNBFs optimized separately at individual twists (Sec.~\ref{subsec:generalization}). We then tile this TC-NNBF to square lattices up to $32\times32$ and rectangular lattices up to $32\times16$, and find that without any further optimization it gives lower energies at periodic boundaries than state-of-the-art unprojected NNBF states optimized on those lattices, and that symmetry projection lowers these energies further (Sec.~\ref{subsec:tiling_props}). We find that the variances per site of the tiled states are nearly constant, suggesting that the quality of the ansatz is maintained across system sizes (e.g., a V-score independent of system size~\cite{VariationalBenchmarks}). Finally, we compute twist-averaged observables and find that the tiled states have spin stripes that persist into the TDL, with a stripe order parameter $M^2_{\mathrm{str}}=9.24(7)\times10^{-3}$, but no long-range $d$-wave pairing (Secs.~\ref{subsec:stripes} and \ref{subsec:pairing}).

\section{\label{subsec:model}Model}

We study the Hubbard model on an $L_x \times L_y$ square lattice,
\begin{equation}
\begin{split}
\hat{\mathcal{H}}(\bm{\theta}) = {}&-\sum_{\mathbf{r},\bm{\delta},\sigma} t_{\bm{\delta}}\, e^{i(\theta_x\delta_x/L_x+\theta_y\delta_y/L_y)}\, \hat{c}^\dagger_{\mathbf{r}+\bm{\delta},\sigma}\hat{c}_{\mathbf{r},\sigma} \\
&+ U\sum_{\mathbf{r}} \hat{n}_{\mathbf{r},\uparrow}\hat{n}_{\mathbf{r},\downarrow},
\end{split}
\label{eq:hamiltonian}
\end{equation}
where $\bm{\delta}$ runs over nearest-neighbor ($t_{\bm\delta}=t$) and next-nearest-neighbor ($t_{\bm\delta}=t'$) displacements. We use $t=1$, $t'=-0.2$, $U=8$ and $1/8$ hole doping. In this regime, stripes, $d$-wave pairing, and their competition are actively debated \cite{StripeOrder,Xu2024,Viteritti2026,RendeSBP2026,Chen2026}. As shown in Eq.~\eqref{eq:hamiltonian}, we use the uniform gauge for the twist $\bm{\theta}=(\theta_x,\theta_y)$, in which the phase of an electron winding around the lattice is spread evenly across each bond and every lattice translation still commutes with $\hat{\mathcal{H}}$. Under a gauge transformation, this is equivalent to the boundary gauge in which $\hat{c}_{\mathbf{r}+L_a\hat{\mathbf{e}}_a}=e^{-i\theta_a}\hat{c}_{\mathbf{r}}$. We note that periodic boundaries (PBC) correspond to $\bm\theta=(0,0)$, and antiperiodic boundaries to $(\pi,0)$ in $x$ (\APBC{x}), $(0,\pi)$ in $y$ (\APBC{y}) and $(\pi,\pi)$ in both directions (APBC).

The twist-averaged expectation value of an observable $\hat{O}$ is
\begin{equation}
\langle \hat{O}\rangle_{\mathrm{TA}} = \frac{1}{(2\pi)^2}\int d^2\theta\, \frac{\langle\psi_{\bm\theta}|\hat{O}(\bm\theta)|\psi_{\bm\theta}\rangle}{\langle\psi_{\bm\theta}|\psi_{\bm\theta}\rangle},
\label{eq:ta}
\end{equation}
where $\psi_{\bm\theta}$ is the variational state with amplitudes $\psi(\mathbf n;\bm\theta)$ and the particle number is the same at every twist (canonical TABC) \cite{LinZongCeperley2001}. Observables that move charge between sites, such as the Hamiltonian itself, the one-body density matrix and the pair correlations of Sec.~\ref{subsec:pairing}, depend on $\bm\theta$ through the link phases of Eq.~\eqref{eq:hamiltonian}, while density and spin correlations do not.

\section{\label{sec:methods}Twist-conditioned neural network backflow}

\subsection{\label{subsec:ansatz}A network conditioned on the twist}

\begin{figure*}[htbp]
    \centering
    \includegraphics[width=\textwidth]{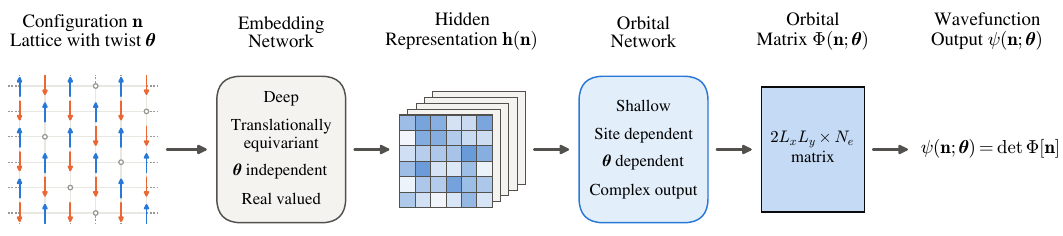}
    \caption{The architecture for a TC-NNBF. An occupation configuration $\mathbf{n}$ of the $L_x\times L_y$ lattice with twist $\bm\theta$ (spins as arrows, holes as open circles) passes through the embedding network, which gives the hidden representation $\mathbf{h}(\mathbf{n})$, a feature vector at every site. The orbital network, conditioned on the twist, turns $\mathbf{h}(\mathbf{n})$ into the orbital matrix $\Phi(\mathbf{n};\bm\theta)$, whose occupied rows give the amplitude $\psi(\mathbf{n};\bm\theta)$ as a determinant. See Appendix~\ref{app:architecture} for more details on the architecture.}
    \label{fig:conditioning}
\end{figure*}

A TC-NNBF writes the amplitude of an occupation configuration $\mathbf{n}$ on a lattice with twist $\bm{\theta}$ as a determinant of configuration-dependent orbitals \cite{OriginalNNBF,LoehrClark2025},
\begin{equation}
\psi(\mathbf{n};\bm\theta) = \det\big(\Phi(\mathbf{n};\bm\theta)[\mathbf{n}]\big),
\end{equation}
where $\Phi$ is a $2L_xL_y\times N_e$ matrix of complex spin orbitals produced by a neural network, with rows for every site and spin and columns for every orbital. $\Phi[\mathbf{n}]$ denotes selecting the rows of $\Phi$ corresponding to the occupied spin orbitals. We use a single spin-mixing determinant \cite{LinLinFullDet} whose orbitals are produced in two parts, an embedding network and an orbital network, as shown in Fig.~\ref{fig:conditioning}.

The embedding network acts on an input configuration as an embedding layer followed by a residual convolutional network \cite{Di_CNN,HFPS,GuACE2026,Chen2026}, and its output is the hidden representation $\mathbf{h}(\mathbf{n})$~\cite{Viteritti2023}, consisting of a feature vector for each site. Because the convolutions are circular, the embedding network commutes with lattice translations and can be applied to a lattice of any size, a property we use in Sec.~\ref{subsec:tiling}.

The orbital network applies a multilayer perceptron (MLP) to the hidden features at each site, with weights shared between sites, and a final linear layer with weights specific to each site that outputs that site's rows of $\Phi$.  The orbital network is conditioned on the twist using feature-wise linear modulation (FiLM) \cite{FiLM}. The twist is first embedded by a small MLP. After each hidden layer $\ell$ of the shared MLP, a linear map of this embedding produces a per-channel scale $\bm\gamma_\ell(\bm\theta)$ and shift $\bm\beta_\ell(\bm\theta)$, which act on that layer's output $\mathbf{z}_\ell$ at every site as $\mathbf{z}_\ell\to\mathbf{z}_\ell\odot(1+\bm\gamma_\ell)+\bm\beta_\ell$. The hidden representation therefore does not depend on the twist, and one evaluation of the embedding network serves every twist, which makes the tiled wavefunctions of Sec.~\ref{subsec:tiling} cheaper. Additional details on the architecture and conditioning are provided in Appendix~\ref{app:architecture}.

\label{subsec:ta_observables}The lattice reflections send $\theta_a$ to $-\theta_a$, so a twist outside the quarter torus $[0,\pi]^2$ is described by the reflection of the TC-NNBF at the corresponding point within the quarter torus. As such, we define our TC-NNBF only on the quarter torus and measure there accordingly. Throughout this work, we evaluate Eq.~\eqref{eq:ta} with equal weights on the $16\times16$ Monkhorst--Pack grid \cite{MonkhorstPack1976} $\theta_a/\pi\in\{\pm1,\pm3,\dots,\pm15\}/16$, which the reflections reduce to the 64 twists $\theta_a/\pi\in\{1,3,\dots,15\}/16$ of the quarter torus.

\subsection{\label{subsec:training}Training over random twists}

The TC-NNBF has a single set of network parameters $\bm\alpha$ that describe every twist. We optimize it by variational Monte Carlo (VMC), minimizing the twist-averaged energy \cite{RendeFoundation2025}
\begin{equation}
\mathcal{L}(\bm\alpha)=\int_{[0,\pi]^2}\frac{d^2\theta}{\pi^2}\,E(\bm\theta),
\label{eq:loss}
\end{equation}
where
\begin{equation}
E(\bm\theta)=\frac{\langle\psi_{\bm\theta}|\hat{\mathcal H}(\bm\theta)|\psi_{\bm\theta}\rangle}{\langle\psi_{\bm\theta}|\psi_{\bm\theta}\rangle}.
\label{eq:energy}
\end{equation}
We keep $(\pi,0)$ and $(0,\pi)$ distinct, rather than folding the quarter torus further by the diagonal mirror. This ensures that any stripes in the system have a preferred stripe direction over the entire torus (as discussed in Sec.~\ref{subsec:observables}). This property will become important in Sec.~\ref{subsec:tiling}, where we combine the TC-NNBF at several twists, among them both $(\pi,0)$ and $(0,\pi)$. That said, in computing twist-averaged observables, one can average over only the half of the quarter torus with lower energy.

Each optimization step uses $N_t$ twists $\bm\theta_1,\dots,\bm\theta_{N_t}$, and each twist has its own $N_c$ Markov chains sampling $|\psi(\mathbf n;\bm\theta_t)|^2$. We write $\mathbf n_{tc}$ for the configuration of chain $c$ at twist $\bm\theta_t$, so a step has $N_c$ samples at each twist and $N_tN_c$ in total. With the local energies $E_{tc}=\langle\mathbf n_{tc}|\hat{\mathcal H}(\bm\theta_t)|\psi_{\bm\theta_t}\rangle/\langle\mathbf n_{tc}|\psi_{\bm\theta_t}\rangle$ and the logarithmic derivatives $O_{k,tc}=\partial\ln\psi(\mathbf n_{tc};\bm\theta_t)/\partial \alpha_k$, the gradient of the twist-averaged energy is estimated as
\begin{equation}
\frac{\partial\mathcal L}{\partial \alpha_k}\approx\frac{1}{N_t}\sum_{t=1}^{N_t}\frac{2}{N_c}\sum_{c=1}^{N_c}\mathrm{Re}\big[O_{k,tc}^*\big(E_{tc}-\bar E_t\big)\big],\label{eq:grad_est}
\end{equation}
where
\begin{equation}
\bar E_t=\frac{1}{N_c}\sum_{c=1}^{N_c}E_{tc}.\label{eq:ebar}
\end{equation}
The inner sum of Eq.~\eqref{eq:grad_est} is the standard VMC estimate of the gradient of $E(\bm\theta_t)$ \cite{QMCtextbook}. The gradient of the twist average is therefore the average of the gradients at the individual twists, with each local energy centered by the mean $\bar E_t$ of its own twist.

Parameters are updated with MARCH \cite{TransformerBF}, a variant of stochastic reconfiguration \cite{QMCtextbook,MinSR}, which preconditions the gradient with the metric
\begin{equation}
S_{kl}=\frac{1}{N_t}\sum_{t=1}^{N_t}\frac{1}{N_c}\sum_{c=1}^{N_c}\mathrm{Re}\big[\Delta O_{k,tc}^*\,\Delta O_{l,tc}\big],
\label{eq:metric}
\end{equation}
regularized by a diagonal shift and an adaptive diagonal scaling. Here $\Delta O_{k,tc}=O_{k,tc}-\bar O_{k,t}$, with $\bar O_{k,t}$ the mean of $O_{k,tc}$ across chains at twist $\bm\theta_t$. $S$ is therefore the average of the metrics at the individual twists \cite{RendeFoundation2025}. A step over $N_t$ twists therefore costs the same as a step at a single twist with $N_tN_c$ samples.

The twists are redrawn periodically during training, each time with a restart of the chains, so that the TC-NNBF sees a continuous distribution of twists rather than a fixed set. The TC-NNBF studied here starts from a fixed-twist NNBF optimized at periodic boundaries, and one twist is pinned there, $\bm\theta_1=\mathbf 0$, while the other $N_t-1$ are drawn uniformly from $[0,\pi]^2$, as discussed in Appendix~\ref{app:scratch}. With one twist pinned, training minimizes $E(\mathbf 0)/N_t+(1-1/N_t)\mathcal L$. The values of $N_t$ and $N_c$ and the remaining settings are given in Appendix~\ref{app:optimization}.

\section{\label{sec:results}TC-NNBF on an $\bm{8\times8}$ lattice}

\subsection{\label{subsec:generalization}Agreement with fixed-twist NNBFs}

\begin{figure}[htbp]
    \centering
    \includegraphics[width=\columnwidth]{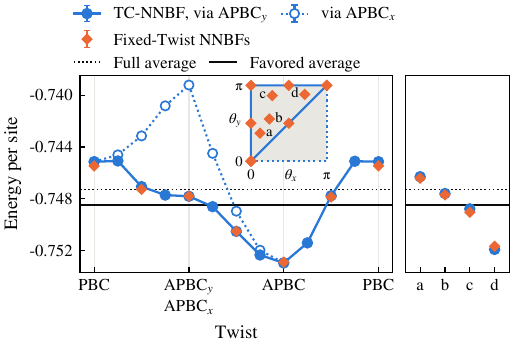}
    \caption{Energy per site of the $8\times8$ Hubbard model around the twist torus. The left panel shows the TC-NNBF along both PBC$\to$\APBC{y}$\to$APBC$\to$PBC and PBC$\to$\APBC{x}$\to$APBC, and fixed-twist NNBFs optimized separately at single twists. The inset shows both paths in the quarter $0\le\theta_x,\theta_y\le\pi$ of the twist torus and the four interior twists a--d, whose energies are shown in the right panel. The horizontal lines are the TC-NNBF's twist averages over the full torus and over the favored half (Table~\ref{tab:boundaries}). Statistical errors are smaller than the symbols.}
    \label{fig:energypath}
\end{figure}

We train a TC-NNBF on the $8\times8$ lattice ($L_x=L_y=L=8$), which is the smallest square lattice that holds a stripe with a spin period of eight sites, as found at this doping on larger lattices~\cite{Xu2024,TransformerBF,Roth2025SC,GuACE2026,Chen2026}. We compare it with fixed-twist NNBFs, which have the same architecture other than the conditioning layers and are optimized independently at ten distinct twists. As shown in Fig.~\ref{fig:energypath}, six of these twists lie on the path PBC$\to$\APBC{y}$\to$APBC$\to$PBC while four lie in the interior.

Apart from PBC, which is fixed as one of the training twists (Sec.~\ref{subsec:training}), every fixed-twist NNBF helps test how the TC-NNBF generalizes to twists it has never seen. Across the ten twists the TC-NNBF differs from the fixed-twist NNBFs by between $-2.5\times10^{-4}$ and $+3.3\times10^{-4}$ per site, with a mean difference of $+0.8(1)\times10^{-4}$. Within two standard errors it agrees with the fixed-twist NNBFs at three twists, \APBC{y}, $\bm\theta=(\pi/2,\pi)$ and APBC. It is lower at the interior twist d, by $2.5\times10^{-4}$, and higher at the other six, by $0.9$ to $3.3\times10^{-4}$. One can generate a fixed-twist NNBF at any given twist from the TC-NNBF, so a lower TC-NNBF energy means that the fixed-twist NNBF was not fully optimized.

\begin{table}[htbp]
\centering
\setlength{\tabcolsep}{3pt}
\renewcommand{\arraystretch}{1.15}
\footnotesize
\begin{tabular}{@{}l l l l@{}}
\toprule
Boundary & $E/N$ & $\sigma^2/N$ & Fixed-twist NNBF \\
\midrule
PBC & $-0.74514(3)$ & $0.030(1)$ & $-0.74546(2)$ \\
\APBC{x} & $-0.73922(2)$ & $0.031(1)$ & -- \\
\APBC{y} & $-0.74781(2)$ & $0.021(1)$ & $-0.74780(9)$ \\
APBC & $-0.75295(3)$ & $0.026(1)$ & $-0.75289(2)$ \\
TABC, full torus & $-0.74729(2)$ & $0.025(1)$ & -- \\
TABC, favored half & $-0.74848(2)$ & $0.023(1)$ & -- \\
\bottomrule
\end{tabular}
\caption{Energy per site $E/N$ and energy variance per site $\sigma^2/N$ of the $8\times8$ TC-NNBF at periodic (PBC) and antiperiodic (APBC) boundaries and twist averaged (TABC). Variance is given as $\sigma^2=\langle H^2\rangle-\langle H\rangle^2$. The last column gives $E/N$ for the fixed-twist NNBFs of Fig.~\ref{fig:energypath}.}
\label{tab:boundaries}
\end{table}

All NNBFs shown in Fig.~\ref{fig:energypath} were optimized in the same way and for the same amount of time, except that the TC-NNBF starts from a fixed-twist NNBF optimized at periodic boundaries (see Appendix~\ref{app:scratch}). The TC-NNBF used in this work therefore took approximately twice as long as a single fixed-twist NNBF run.

Despite starting from the fixed-twist NNBF at PBC and including the PBC point while training, the TC-NNBF performs worst at the PBC twist, with a difference of $3.3\times10^{-4}$.
A TC-NNBF trained in the same way from random parameters instead
gives an even larger error, $3.7\times10^{-3}$ above the seeded TC-NNBF at PBC, even after additional training (Appendix~\ref{app:scratch}).
It appears as though periodic boundaries are the hardest point for a TC-NNBF.
This may come from the eightfold degenerate shell of the last electron of each spin at PBC on the $8\times8$ lattice; a generic twist has a closed shell.

For the exact ground states the energies at a twist $(\theta_x,\theta_y)$ and at its mirror image $(\theta_y,\theta_x)$ are equal, since the two states are related by the diagonal reflection. However, when training a TC-NNBF we find that this symmetry is broken. Along PBC$\to$\APBC{x}$\to$APBC (Fig.~\ref{fig:energypath}, dotted line) its energy lies above that along the mirror path, by $8.6\times10^{-3}$ at \APBC{x} compared with \APBC{y}, and the interior twists a--d lie $0.4$ to $3.7\times10^{-3}$ below their mirror images. This difference emerges because the TC-NNBF forms a stripe with the same orientation at every twist (Sec.~\ref{subsec:observables}). The diagonal reflection maps each twist onto its mirror image, so the TC-NNBF evaluated at the lower energy twist, with the configuration reflected, is an equally valid variational state at the higher energy twist. Unless stated otherwise, the TABC observables we report therefore average over the favored half, $\theta_y\ge\theta_x$.

\subsection{\label{subsec:observables}Observables of the TC-NNBF}

\begin{figure*}[htbp]
    \centering
    \includegraphics[width=\textwidth]{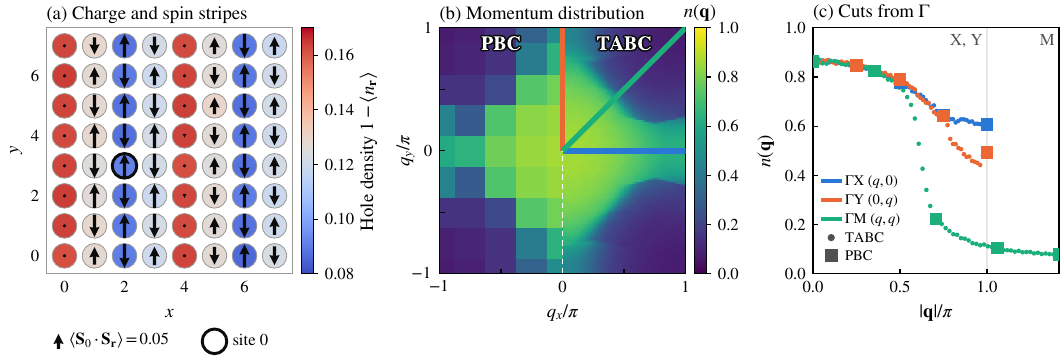}
    \caption{Twist-averaged observables of the $8\times8$ TC-NNBF. (a) Hole density $1-\langle\hat n_{\mathbf r}\rangle$ (color) and spin correlation $\langle\hat{\mathbf{S}}_{\mathbf 0}\cdot\hat{\mathbf{S}}_{\mathbf r}\rangle$ (arrows, capped at $0.08$) from the circled reference site, twist-averaged over the full quarter torus. (b) Momentum distribution $n(\mathbf{q})$ at periodic boundaries where only the 64 crystal momenta of the lattice are available (left half), and evaluated at $128\times128$ crystal momenta from the TC-NNBF (right half). Colored lines mark the cuts of (c). (c) $n(\mathbf{q})$ from $\Gamma=(0,0)$ toward $\mathrm{X}=(\pi,0)$ (across the stripes), $\mathrm{Y}=(0,\pi)$ (along the stripes) and $\mathrm{M}=(\pi,\pi)$, for arbitrary twists (dots) and at periodic boundaries (squares).
    PBC values are from the same TC-NNBF at $\bm{\theta}=0$.}
    \label{fig:observables}
\end{figure*}

We measure both the hole density,
\begin{equation}
h(\mathbf{r}) = 1-\langle\hat{n}_{\mathbf{r}}\rangle_{\mathrm{TA}}, \label{eq:charge}
\end{equation}
and the spin-spin correlation,
\begin{equation}
C(\mathbf{r}) = \frac{1}{N_R}\sum_{\mathbf{r}_0\in R}\langle\hat{\mathbf{S}}_{\mathbf{r}_0}\cdot\hat{\mathbf{S}}_{\mathbf{r}_0+\mathbf{r}}\rangle_{\mathrm{TA}},
\label{eq:realspace}
\end{equation}
where $\hat{n}_{\mathbf{r}}=\hat{n}_{\mathbf{r},\uparrow}+\hat{n}_{\mathbf{r},\downarrow}$, $\hat{\mathbf{S}}_{\mathbf{r}}=\frac12\sum_{\sigma\sigma'}\hat{c}^\dagger_{\mathbf{r},\sigma}\bm{\tau}_{\sigma\sigma'}\hat{c}_{\mathbf{r},\sigma'}$ with the Pauli matrices $\bm\tau$, and $R$ is a set of $N_R$ equivalent reference sites. Because this wavefunction is not translationally invariant, we average the spin-spin correlation functions measured from the 16 sites in the columns with low hole density (corresponding to $x=2$ and $6$ in Fig.~\ref{fig:observables}).

 In Fig.~\ref{fig:observables}a, we show the twist-averaged charge stripe, as well as the twist-averaged spin stripe. Similar to previous work \cite{StripeOrder,ODLRO_ex2,Xu2024,Chen2026,RendeSBP2026}, we find regions of antiferromagnetic domains that flip across hole-rich columns. Interestingly, we find that the TC-NNBF keeps a fixed stripe orientation at every twist, and the location of the stripes does not vary. This may come from the fact that the TC-NNBF is a smooth function of $\bm\theta$, which is also what makes a twist and its mirror image inequivalent for the TC-NNBF (Sec.~\ref{subsec:generalization}).

We also look at the momentum distribution, given at a twist $\bm\theta$ as
\begin{equation}
n(\mathbf{k}+\bm\theta/L) = \frac{1}{N}\sum_{\mathbf{r},\mathbf{r}'}e^{-i\mathbf{k}\cdot(\mathbf{r}-\mathbf{r}')}\langle\hat{c}^\dagger_{\mathbf{r},\sigma}\hat{c}_{\mathbf{r}',\sigma}\rangle_{\bm\theta},
\label{eq:nq}
\end{equation}
for either spin $\sigma$, where $\mathbf{k}$ runs over the $L^2$ wavevectors $2\pi\mathbf{m}/L$ of plane waves periodic on the lattice and $\langle\cdot\rangle_{\bm\theta}$ is the expectation value in $\psi_{\bm\theta}$. In the uniform gauge of Eq.~\eqref{eq:hamiltonian} these plane waves are the same at every twist, and the twist enters only through their energies. The plane wave with wavevector $\mathbf{k}$ has the band energy of crystal momentum $\mathbf{q}=\mathbf{k}+\bm\theta/L$. Throughout this work crystal momentum refers to $\mathbf q$, which does not depend on the gauge and equals $\mathbf k$ at periodic boundaries. Each twist therefore shifts the $L^2$ crystal momenta at which the momentum distribution is known.
At periodic boundaries these are the 64 crystal momenta of the $8\times8$ lattice, while using arbitrary twists fills the entire Brillouin zone
(see Fig.~\ref{fig:observables}b).

As shown in Fig.~\ref{fig:observables}, along $\Gamma$M, the cut from $\Gamma=(0,0)$ to $\mathrm{M}=(\pi,\pi)$, the occupation falls from $0.82$ to $0.22$ between two neighboring crystal momenta of the $8\times8$ lattice, at $\abs{\mathbf{q}}=0.35\pi$ and $0.71\pi$, and only the additional twists resolve where it falls, with $n=1/2$ at $\abs{\mathbf{q}}\approx0.61\pi$. The twists also resolve the anisotropy of the stripe state. Across the stripes, toward $\mathrm{X}=(\pi,0)$, $n(\mathbf{q})$ levels off near $0.6$ beyond $\abs{\mathbf{q}}\approx0.8\pi$, while along them, toward $\mathrm{Y}=(0,\pi)$, it keeps falling to $0.44$ near $0.96\pi$ before rising at Y.

\section{\label{subsec:tiling}Tiling to larger lattices from a TC-NNBF}

\begin{figure*}[htbp]
    \centering
    \includegraphics[width=\textwidth]{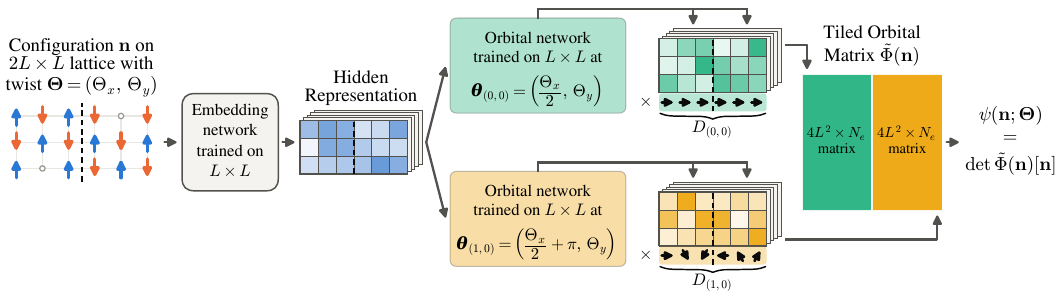}
    \caption{Building a wavefunction on a $2L\times L$ lattice ($m_x=2$ and $m_y=1$) at twist $\bm\Theta=(\Theta_x,\Theta_y)$ from an $L\times L$ TC-NNBF with $N_e$ orbitals. The configuration $\mathbf{n}$ covers two $L\times L$ cells, and the embedding network runs on the full lattice to give the hidden representation over both cells. The orbital network, with the same weights in both cells, is applied at the two twists of Eq.~\eqref{eq:blocktwists} and gives one block of orbitals at each, drawn with the orbitals of each site stacked. The gauge transformations $D_{(0,0)}$ and $D_{(1,0)}$ (Eq.~\eqref{eq:gauge}) multiply each block by phases, drawn as one phasor on the unit circle for each value of $x$.
    The two blocks are reshaped to form the tiled orbital matrix $\tilde\Phi(\mathbf{n})$.}
    \label{fig:tiling}
\end{figure*}

We develop a technique to construct a TC-NNBF on an $m_xL\times m_yL$ lattice, for integers $m_x$ and $m_y$, directly from a TC-NNBF on a smaller $L\times L$ lattice (Fig.~\ref{fig:tiling}).

\subsection{\label{subsec:tiling_momenta}Crystal momenta of the larger lattice}

On the larger lattice at twist $\bm\Theta=(\Theta_x,\Theta_y)$ there are $m_xm_yL^2$ allowed crystal momenta, which, in the convention of Eq.~\eqref{eq:nq}, are
\begin{equation}
    \mathbf q=\frac{M^{-1}(2\pi\mathbf j+\bm\Theta)}{L},
    \label{eq:largerlatticecrystalmomenta}
\end{equation}
where $M=\mathrm{diag}(m_x,m_y)$ and $\mathbf j=(j_x,j_y)$ is a vector of integers with $0\le j_a<m_aL$. To construct the wavefunction on the larger lattice, we note that the allowed crystal momenta of the larger lattice are exactly the allowed crystal momenta of the $L\times L$ lattice at the $m_xm_y$ twists
\begin{equation}
\bm\theta_{\mathbf p}=M^{-1}(\bm\Theta+2\pi\mathbf p)=\Big(\frac{\Theta_x+2\pi p_x}{m_x},\,\frac{\Theta_y+2\pi p_y}{m_y}\Big),
\label{eq:blocktwists}
\end{equation}
where $\mathbf p=(p_x,p_y)$ is a vector of integers with $0\le p_a<m_a$. To see this, we write $\mathbf j=M\bm\nu+\mathbf p$ with $0\le\nu_a<L$, so that
\begin{equation}
    \mathbf q=\frac{2\pi\bm\nu+\bm\theta_{\mathbf p}}{L}.
\end{equation}
At fixed $\mathbf p$, taking all $\bm\nu$ gives the $L^2$ allowed crystal momenta of the $L\times L$ lattice at twist $\bm\theta_{\mathbf p}$, while taking all $\mathbf p$ and $\bm\nu$ together gives each allowed crystal momentum of the larger lattice in Eq.~\eqref{eq:largerlatticecrystalmomenta} exactly once.

\subsection{\label{subsec:tiling_ni}Exact tiling without interactions}

It is easiest to understand our construction for the interacting system by first tiling the non-interacting Hamiltonian exactly. In the uniform gauge of Eq.~\eqref{eq:hamiltonian}, the $L\times L$ lattice at twist $\bm\theta_{\mathbf p}$ has the hopping phase $e^{i\bm\theta_{\mathbf p}\cdot\bm\delta/L}=e^{iM^{-1}(\bm\Theta+2\pi\mathbf p)\cdot\bm\delta/L}$, which is the hopping phase of the larger lattice at twist $\bm\Theta+2\pi\mathbf p$. Tiling a single-particle orbital of the $L\times L$ lattice at $\bm\theta_{\mathbf p}$ over the $m_xm_y$ cells therefore gives an exact single-particle orbital of the larger lattice at
twist $\bm\Theta+2\pi\mathbf p$, with the same energy. Every orbital must, however, describe the larger lattice at the same twist $\bm\Theta$. On the larger lattice a shift of the twist by $2\pi\mathbf p$ is a gauge transformation, $D_{\mathbf p}^\dagger\hat{\mathcal H}(\bm\Theta)D_{\mathbf p}=\hat{\mathcal H}(\bm\Theta+2\pi\mathbf p)$, with
\begin{equation}
D_{\mathbf p}=\mathrm{diag}\big(e^{-2\pi i M^{-1}\mathbf p\cdot\mathbf r/L}\big),
\label{eq:gauge}
\end{equation}
which multiplies the single-particle orbital at site $\mathbf r=(x,y)$ of the larger lattice by a phase, the same for both spins. We therefore first tile each orbital at $\bm\theta_{\mathbf p}$ and then multiply it by $D_{\mathbf p}$, which gives an orbital of the larger lattice at $\bm\Theta$ with the same energy. Repeating this for all $\bm\theta_{\mathbf p}$ gives an exact construction of all single-particle orbitals of the $m_x L \times m_y L$ lattice at twist $\bm\Theta$ from the single-particle orbitals of the $L \times L$ lattice at $m_x m_y$ twists.

Constructing the exact ground state from the single-particle orbitals on the $m_x L \times m_y L$ lattice requires filling the lowest orbitals at all twists $\bm\theta_{\mathbf p}$ up to a common Fermi level. This gives the exact ground state of the larger lattice as a Slater determinant, which comes from selecting the occupied rows of
\begin{equation}
\tilde\Phi^{\mathrm{NI}} = \big[\,\cdots\,\big|\,D_{\mathbf p}\Phi^{\mathrm{NI}}(\bm\theta_{\mathbf p})\,\big|\,\cdots\,\big],
\label{eq:tiling}
\end{equation}
with one block for each $\mathbf p$, where $\Phi^{\mathrm{NI}}(\bm\theta_{\mathbf p})$ is the non-interacting analog of $\Phi(\mathbf n;\bm\theta_{\mathbf p})$, whose $N_{\mathbf p}$ columns are the tiled single-particle orbitals at $\bm\theta_{\mathbf p}$ under the Fermi level. The $N_{\mathbf p}$ need not be equal, but they must sum to the number of electrons on the larger lattice.

\subsection{\label{subsec:tiling_net}Tiling the interacting network}

For the interacting system, the tiling follows the same structure as for the non-interacting system. We have designed the architecture (Fig.~\ref{fig:conditioning}) so that the TC-NNBF trained on the $L\times L$ lattice is used on the larger lattice with the same parameters.
By construction, the embedding network can be evaluated on a configuration $\mathbf{n}$ of any lattice size. In our instantiation it is made of convolutions with circular padding, so the same convolutions give the hidden representation $\mathbf h(\mathbf n)$ on the larger lattice (Sec.~\ref{subsec:ansatz}).
The orbital network acts on each site separately, taking only the hidden representation of that site and the twist, so at each twist $\bm\theta_{\mathbf p}$ it gives an orbital matrix $\Phi(\mathbf n;\bm\theta_{\mathbf p})$ with a row for every site and spin of the larger lattice. On the larger lattice, each site uses the weights of the final layer that belong to the site it occupies within its $L\times L$ cell.
These matrices take the place of $\Phi^{\mathrm{NI}}(\bm\theta_{\mathbf p})$ in Eq.~\eqref{eq:tiling}, and the amplitude of the larger lattice is $\psi(\mathbf n;\bm\Theta)=\det\tilde\Phi(\mathbf n)[\mathbf n]$. The $L\times L$ TC-NNBF is trained at a fixed number of electrons $N_e$, so each block contributes $N_e$ orbitals rather than the number set by a common Fermi level. The tiled matrix therefore has $m_xm_yN_e$ columns, the number of electrons on the larger lattice at the same doping.

One $L\times L$ TC-NNBF therefore gives a variational wavefunction on any $m_xL\times m_yL$ lattice at any twist, without optimization on that lattice.
Other neural network states are usually optimized further on the larger lattice after transfer learning (e.g., for an additional $10^3$ steps on $32\times32$ \cite{Chen2026} or 2000 GPU hours on $24\times24$ \cite{RendeSBP2026}), while our tiled states give good energies with no additional optimization.
Additionally, the tiled wavefunction is itself conditioned on $\bm\Theta$, so twist-averaged energies and observables of the larger lattice follow from Eq.~\eqref{eq:ta} as on the $L\times L$ lattice.

In our implementation, the TC-NNBF is trained only on the quarter torus $[0,\pi]^2$, while the twists $\bm\theta_{\mathbf p}$ cover the full torus. To map an arbitrary twist from the full $[0, 2\pi]^2$ torus, each component of $\bm\theta_{\mathbf p}$ is first brought into $(-\pi,\pi]$ by a shift of $2\pi$, using the gauge transformation of Eq.~\eqref{eq:gauge}.
A twist $\bm\theta_{\mathbf p}$ whose nonzero components are both negative is evaluated with the complex conjugate orbitals, $\Phi(\mathbf n;\bm\theta)=\Phi^*(\mathbf n;-\bm\theta)$, since $\hat{\mathcal H}(-\bm\theta)=\hat{\mathcal H}(\bm\theta)^*$.
If only $\theta_y$ is negative, we evaluate the TC-NNBF at $(\theta_x,-\theta_y)$ on the mirrored configuration $\mathbf n'$, since the mirror $y\to-y$ maps $\hat{\mathcal H}(\theta_x,\theta_y)$ to $\hat{\mathcal H}(\theta_x,-\theta_y)$. If only $\theta_x$ is negative, we first take the complex conjugate and then apply the mirror. We use $y\to-y$ rather than $x\to-x$ because the stripes run along $y$, so this mirror leaves them in place and the orbitals of every block describe the same stripe pattern. Together, these operations take every twist into the quarter torus $[0,\pi]^2$ on which the TC-NNBF is trained. Because the hidden representation does not depend on the twist, at any lattice size it only needs to be evaluated once for $\mathbf{n}$ and once for $\mathbf{n}'$, no matter how many twists the tiling uses.

For a single lattice at a single twist $\bm\Theta$, one could instead optimize separate fixed-twist NNBFs at only the $m_xm_y$ twists $\bm\theta_{\mathbf p}$ and tile them. Separately optimized NNBFs will not necessarily agree on the orientation or position of the stripes, and stripes that do not line up between blocks raise the energy of the tiled state. The TC-NNBF instead keeps one stripe pattern at every twist (Sec.~\ref{subsec:observables}). Even when we align the stripes of separately optimized NNBFs by hand, we find empirically (at least in the case we tried) that the tiling of the TC-NNBF gives the lower energy.

\subsection{\label{subsec:tiling_sym}Symmetry projection of the tiled state}

The exact ground state has the symmetries of the Hamiltonian, and projecting a variational state onto a symmetry sector often lowers its energy~\cite{TaharaImada2008,GustavoSym,SymCarleo,NomuraSym2021,RehDesign2023,LoehrClark2025}. The gain from projection, as from any finite sum of wavefunctions, vanishes in the thermodynamic limit, but on finite lattices it lowers the energy at the cost of summing over the part of the symmetry group that the unprojected state does not already preserve. Neural network backflow states differ in how much symmetry they preserve. Those of Refs.~\cite{RendeSBP2026,Chen2026} are translation invariant and therefore need only be projected onto the point group and spin inversion. By construction, our tiled state includes part of the translation symmetry.  Translating a configuration on an $m_xL \times m_yL$ lattice by $L$ translates the hidden representation, because the embedding network is translationally equivariant, and leaves the per-site weights unchanged, because they repeat with period $L$. The phases from $D_{\mathbf p}$ differ by a constant between blocks, so at every twist $\bm\Theta$ the tiled state is an exact eigenstate of translations by $L$ with eigenvalue $+1$. Projection onto a sector of total crystal momentum therefore needs only the $L^2$ translations within one cell, independent of the size of the larger lattice.

\section{\label{sec:tiled}Observables of tiled states up to $\bm{32\times32}$}

\subsection{\label{subsec:tiling_props}Tiled energetics}

\begin{table*}[htbp]
\centering
\setlength{\tabcolsep}{4pt}
\renewcommand{\arraystretch}{1.1}
\begin{tabular}{@{}l l l l l l l l@{}}
\toprule
 & & & \multicolumn{2}{c}{Unprojected} & \multicolumn{2}{c}{Projected} & \\
\cmidrule(lr){4-5}\cmidrule(lr){6-7}
Lattice & Ansatz & BC & $E/N$ & $\sigma^2/N$ & $E/N$ & $\sigma^2/N$ & Projection \\
\midrule
$8\times8$
 & TC-NNBF (this work) & TABC & $-0.74848(2)$ & $0.023(1)$ & -- & & -- \\
 & TC-NNBF (this work) & PBC & $-0.74514(3)$ & $0.030(1)$ & $-0.74714(3)$ & -- & T, M, S \\
 & Transformer backflow \cite{TransformerBF} & PBC & $-0.7447$ & & -- & & -- \\
 & ViT determinant backflow \cite{Viteritti2026} & PBC & $-0.74512(1)$ & $0.037$ & $-0.74993(1)$ & $0.019$ & T, R \\
 & ViT Pfaffian backflow \cite{Viteritti2026} & PBC & $\mathbf{-0.74705(1)}$ & $0.037$ & $\mathbf{-0.75058(1)}$ & $0.016$ & T, R \\
\midrule
$16\times16$
 & TC-NNBF (this work) & TABC & $-0.74608(5)$ & $0.025(1)$ & -- & & -- \\
 & TC-NNBF (this work) & PBC & $\mathbf{-0.74455(4)}$ & $0.027(1)$ & $-0.74508(5)$ & -- & T, M, S \\
 & & & & & $\mathbf{-0.74619(14)}$ & & Lanczos \\
 & SCALE \cite{GuACE2026} & PBC & $-0.7373$ & & -- & & -- \\
 & ACE \cite{GuACE2026} & PBC & $-0.7430$ & & -- & & -- \\
 & BCS backflow \cite{RendeSBP2026} & PBC & -- & & $-0.74411(1)$ & $0.037(1)$ & M, R \\
 & Pfaffian backflow \cite{Chen2026} & PBC & $-0.74372(1)$ & $0.0346(5)$ & $-0.74533(1)$ & $0.0272(5)$ & M, S \\
 & NN-fPEPS \cite{Chen2026} & PBC & $-0.74144(4)$ & $0.0474(8)$ & $-0.74467(2)$ & $0.037(3)$ & M, S \\
 & MR-nVAFQMC \cite{ShangYang2026} & PBC & -- & & $\mathbf{-0.7466(38)}$ & & M, S \\
\midrule
$24\times24$
 & TC-NNBF (this work) & TABC & $-0.74571(5)$ & $0.027(3)$ & -- & & -- \\
     & TC-NNBF (this work) & PBC & $\mathbf{-0.74544(4)}$ & $0.025(2)$ & $\mathbf{-0.74581(4)}$ & -- & T, M, S \\
 & BCS backflow \cite{RendeSBP2026} & PBC & -- & & $-0.74397(1)$ & $0.054(1)$ & M, R \\
 & Pfaffian backflow \cite{Chen2026} & PBC & $-0.74457(2)$ & $0.0358(4)$ & $\mathbf{-0.74585(1)}$ & $0.0257(3)$ & M, S \\
\midrule
$32\times32$
 & TC-NNBF (this work) & TABC & $-0.74555(6)$ & $0.027(3)$ & -- & & -- \\
 & TC-NNBF (this work) & PBC & $\mathbf{-0.74543(4)}$ & $0.027(3)$ & $\mathbf{-0.74582(5)}$ & -- & T, M, S \\
 & Pfaffian backflow \cite{Chen2026} & PBC & $-0.74453$ & $0.048$ & $-0.74569(1)$ & $0.0294(5)$ & M, S \\
 & NN-fPEPS \cite{Chen2026} & PBC & $-0.74032$ & $0.081$ & $-0.74257(2)$ & $0.0502(7)$ & M, S \\
 & VPQMC \cite{Shi2026} & PBC & $\mathbf{-0.7459(24)}$ & & -- & & -- \\
 & MR-nVAFQMC \cite{ShangYang2026} & PBC & -- & & $\mathbf{-0.7476(37)}$ & & M, S \\
\midrule
$16\times8$
 & TC-NNBF (long side) & TABC & $-0.74616(2)$ & $0.027(2)$ & -- & & -- \\
 & TC-NNBF (long side) & PBC & $\mathbf{-0.74500(3)}$ & $0.025(1)$ & $\mathbf{-0.74606(5)}$ & -- & T, M, S \\
 & Transformer backflow \cite{TransformerBF} & PBC & $-0.7419$ & & -- & & -- \\
\midrule
$24\times8$
 & TC-NNBF (long side) & TABC & $-0.74583(3)$ & $0.026(1)$ & -- & & -- \\
 & TC-NNBF (long side) & PBC & $\mathbf{-0.74533(3)}$ & $0.026(1)$ & $\mathbf{-0.74607(5)}$ & -- & T, M, S \\
 & Transformer backflow \cite{TransformerBF} & PBC & $-0.7423$ & & -- & & -- \\
\midrule
$32\times8$
 & TC-NNBF (long side) & TABC & $-0.74583(3)$ & $0.026(1)$ & -- & & -- \\
 & TC-NNBF (long side) & PBC & $\mathbf{-0.74536(3)}$ & $0.025(2)$ & $\mathbf{-0.74585(5)}$ & -- & T, M, S \\
 & Transformer backflow \cite{TransformerBF} & PBC & $-0.7420$ & & -- & & -- \\
\midrule
$32\times16$
 & TC-NNBF (long side) & TABC & $-0.74560(4)$ & $0.026(2)$ & -- & & -- \\
 & TC-NNBF (long side) & PBC & $\mathbf{-0.74534(4)}$ & $0.027(2)$ & $\mathbf{-0.74576(5)}$ & -- & T, M, S \\
 & TC-NNBF (short side) & PBC & $-0.74475(4)$ & $0.027(2)$ & -- & & -- \\
 & SCALE (long side) \cite{GuACE2026} & PBC & $-0.7371$ & & -- & & -- \\
 & SCALE (short side) \cite{GuACE2026} & PBC & $-0.7359$ & & -- & & -- \\
\bottomrule
\end{tabular}
\caption{Energy per site of the Hubbard model at $t'=-0.2$, $U=8$ and $1/8$ hole doping, with the variance per site where reported. Our energies beyond $8\times8$ are from states tiled from the $8\times8$ TC-NNBF (Sec.~\ref{subsec:tiling}), with no further optimization. Our TABC values average over the favored half on the square lattices and over the full grid on the rectangular lattices, where the two directions are inequivalent. The last column lists the symmetries projected onto, T lattice translations (built into the states of Refs.~\cite{RendeSBP2026,Chen2026}), R rotations, M the two lattice mirrors and S spin inversion, and Lanczos marks one Lanczos step applied to our unprojected state (Appendix~\ref{app:lanczos}). Our projected energies come from the mixed estimator of Eq.~\eqref{eq:mixed}, which does not give a variance. NN-fPEPS is a neural-network fermionic PEPS, and MR-nVAFQMC and VPQMC are projector Monte Carlo states. On the rectangular lattices the stripes run along the long or the short side as reported. Bold marks the energies at PBC that no other energy in this table on the same lattice lies below by more than the combined statistical error, separately without and with projection, with Lanczos counted as projected.}
\label{tab:benchmark}
\end{table*}

The construction of Sec.~\ref{subsec:tiling} gives a TC-NNBF on each larger lattice, and even without further optimization its energetics are very good. To compare with other results, we consider the model at periodic boundary conditions on square and rectangular lattices (Table~\ref{tab:benchmark}). Among the NNBF states without symmetry projection in Table~\ref{tab:benchmark}, our tiled states have the lowest energies on the square lattices for $L=16,24,32$ and on the three rectangular $8 \times \{16,24,32\}$ lattices as well as the $16 \times 32$ lattice. They lie below the next best result on the square lattices, the Pfaffian backflow of Ref.~\cite{Chen2026}, by at least $8\times10^{-4}$ per site, and below the next best on the rectangular lattices~\cite{TransformerBF,GuACE2026} by at least $3\times10^{-3}$ per site. These lower energies are remarkable because they require no training or optimization on the larger lattices, making them very accessible to generate even with limited computational resources.
Interestingly, our tiled states are single determinants, while the backflow states of Ref.~\cite{Chen2026} use a Pfaffian mean field. Our variance per site lies between $0.023$ and $0.030$ on every lattice, so the V-score~\cite{VariationalBenchmarks} does not grow with the system size. This variance per site is lower than that of all the other unprojected states in Table~\ref{tab:benchmark} and comparable to that of the projected Pfaffian backflow.

\begin{figure}[htbp]
    \centering
    \includegraphics[width=\columnwidth]{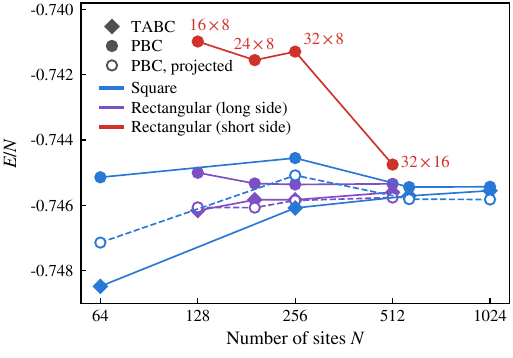}
    \caption{Energy per site against the number of sites $N$ on the lattices of Table~\ref{tab:benchmark}. The $N=64$ energies come from the $8\times8$ TC-NNBF, and all other energies are from unoptimized tiled states generated from it (Sec.~\ref{subsec:tiling}). For the rectangular lattices, long side and short side give the direction of the stripes.
    Error bars are smaller than the symbols.}
    \label{fig:esize}
\end{figure}

We project each tiled state onto translations, the two lattice mirrors and spin inversion, in the sector of largest weight, without optimizing the projected state (Appendix~\ref{app:symmetry_projection}). As shown in Table~\ref{tab:benchmark}, at $32\times32$ this gives $-0.74582(5)$, below the projected Pfaffian backflow of Ref.~\cite{Chen2026} by $1.3(0.5)\times10^{-4}$ per site. It lies within the errors of a multi-reference variational state $-0.7476(37)$~\cite{ShangYang2026} and of a variational projector Monte Carlo state $-0.7459(24)$~\cite{Shi2026}.   At $24\times24$, we are also within one sigma ($0.4(0.4)\times10^{-4}$) of the projected Pfaffian backflow, and at $16\times 16$ we are $2.5 \times 10^{-4}$ above it. Interestingly, our energies improve relative to the Pfaffian backflow as the lattice grows. The projected Pfaffian backflow was optimized with the projection included on each lattice, while all of our energies come from one TC-NNBF trained only on the $8\times8$ lattice, for about 300 GPU hours. For comparison, the projected BCS backflow of Ref.~\cite{RendeSBP2026} used about 2000 GPU hours on the $24\times24$ lattice. At $16\times16$, one Lanczos step applied to the unprojected tiled state instead of the symmetry projection gives $-0.74619(14)$, below the projected Pfaffian backflow by $8.6(1.4)\times10^{-4}$ per site (Appendix~\ref{app:lanczos}).

To understand the energetics as we approach the thermodynamic limit, we show our energies on the square and rectangular lattices against the number of sites in Fig.~\ref{fig:esize}. They converge as the lattice grows.
From $24\times24$ to $32\times32$ the energies of the tiled states at periodic boundaries, with and without projection, change by $1\times10^{-5}$ per site.
The twist average approaches the energy at periodic boundaries from below, and the difference between them falls from $1.5\times10^{-3}$ per site at $16\times16$ to $1.2\times10^{-4}$ at $32\times32$. At $32\times32$ the twist average and the energies at periodic boundaries, with and without projection, of the tiled state and the projected Pfaffian backflow all lie between $-0.7458$ and $-0.7454$ per site.

We note that improving the $L\times L$ TC-NNBF improves the tiled state. The tiled wavefunction is never seen during training, and the energy of the larger lattice depends on correlations across cell boundaries that the $8\times8$ energy does not test. Nevertheless, taking wavefunctions close to the end of training, the twist average of the $8\times8$ TC-NNBF falls by $3.2\times10^{-4}$, and the energies of the untrained $16\times16$, $24\times24$ and $32\times32$ tilings at periodic boundaries fall by $4.3$, $3.6$ and $2.9\times10^{-4}$ (Appendix~\ref{app:checkpoints}), so an improvement of the $L\times L$ TC-NNBF carries over to every lattice tiled from it. This suggests that additional improvements to energy can be realized in larger lattices by spending more optimization time on the $8 \times 8$ lattice.

\subsection{\label{subsec:stripes}Stripe order}

The tiled states give spin correlations on lattices up to $32\times32$ from a TC-NNBF trained only on $8\times8$, which we use to characterize the stripe order that competes with superconductivity in this regime~\cite{RendeSBP2026,Chen2026}. We find that the stripes persist into the thermodynamic limit.

The stripe order parameter is
\begin{equation}
M_{\mathrm{str}}^2=\frac{1}{4N}\sum_{\alpha=1}^{4}S(\mathbf{k}_\alpha),
\label{eq:mstr}
\end{equation}
where $N$ is the total number of sites ($L^2$ on a square lattice) and $S(\mathbf{k})$ is the spin structure factor
\begin{equation}
S(\mathbf{k})=\sum_{\mathbf{r}}e^{i\mathbf{k}\cdot\mathbf{r}}\big\langle\hat{\mathbf{S}}_{\mathbf{0}}\cdot\hat{\mathbf{S}}_{\mathbf{r}}\big\rangle,
\label{eq:Sk}
\end{equation} and $\mathbf{k}_\alpha\in\{(\pi\pm q,\pi),(\pi,\pi\pm q)\}$ are its four peak wavevectors. For our states $q=\pi/4$, so the stripes are half filled, with spin period $8$ and charge period $4$. Half-filled stripes are also found with the Pfaffian backflow and NN-fPEPS \cite{Chen2026} and on $16\times16$ with a multi-reference projector Monte Carlo state \cite{ShangYang2026}, while the variational projector Monte Carlo state of Ref.~\cite{Shi2026} has $2/3$-filled stripes on $32\times16$ and $32\times32$. Because our states break translation symmetry, every correlation is averaged over all $N$ reference sites, which makes it comparable with those of translation-invariant states.

\begin{figure}[htbp]
    \centering
    \includegraphics[width=\columnwidth]{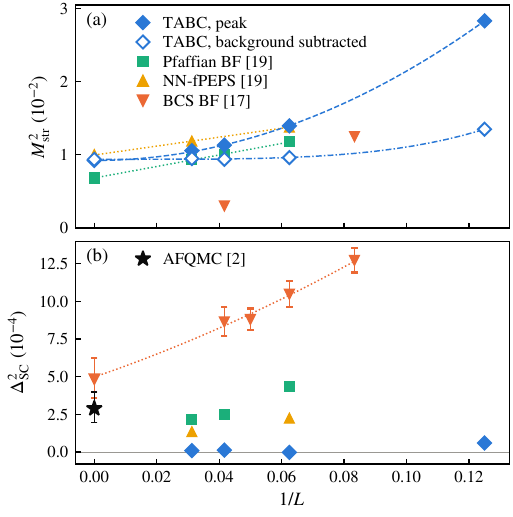}
    \caption{Stripe and pairing order of the $8\times8$ TC-NNBF and of the states tiled from it. (a) Stripe order parameter $M^2_{\mathrm{str}}$ (filled) and its background-subtracted form $\tilde M^2_{\mathrm{str}}$ of Eq.~\eqref{eq:bl} (open) against $1/L$. The dashed and dash-dotted lines are weighted fits of the forms $a+c/L^2$ and $a+d/L^4$ to our values over $L=8$ to $32$. Literature values use $M^2_{\mathrm{str}}$.
    (b) $d$-wave order parameter $\Delta^2_{\mathrm{SC}}$ of Eq.~\eqref{eq:delta2} against $1/L$.
    Some literature values and fits are extracted from figures. Error bars of our values are smaller than the symbols where not visible.
    }
    \label{fig:orders}
\end{figure}

In a state with stripe order, the spin correlation keeps oscillating at the peak wavevectors at large $r$, and this long-range part sets the limit of $M^2_{\mathrm{str}}$. The finite-size correction comes from the rest of the correlation, $f(\mathbf r)$, which vanishes at large $r$. Averaged over the four peaks,
\begin{equation}
M^2_{\mathrm{str}}=m^2+\frac{1}{4N}\sum_{\alpha=1}^{4}\sum_{\mathbf r}e^{i\mathbf k_\alpha\cdot\mathbf r}f(\mathbf r),
\label{eq:mstr_fs}
\end{equation}
where $m^2$ is the stripe order parameter in the thermodynamic limit; the finite-size correction then depends on how slowly $f(\mathbf r)$ decays. In the exact ground state the stripe breaks spin-rotation symmetry, and its Goldstone modes, spin waves whose energy vanishes at long wavelength, make $f(\mathbf r)$ decay as $1/r$~\cite{Huse1988,NeubergerZiman1989}. The sum then grows as $L$, so $M^2_{\mathrm{str}}$ approaches its limit linearly in $1/L$, the form used in Ref.~\cite{Chen2026}. If instead $f(\mathbf r)$ is short ranged, the sum converges to a constant that does not depend on $L$, so the order parameter converges with a correction proportional to $1/L^2$. The fits below show that our tiled states do not transparently exhibit the expected long-wavelength spin waves.

The sum over $f(\mathbf r)$ in Eq.~\eqref{eq:mstr_fs} is a background that $S(\mathbf k)$ also has at the neighboring momenta, and subtracting it gives the background-subtracted stripe order parameter
\begin{equation}
\tilde M^2_{\mathrm{str}}=\frac{1}{4N}\sum_{\alpha=1}^{4}\Big[S(\mathbf k_\alpha)-\tfrac12 S(\mathbf k_\alpha+\bm\delta_\alpha)-\tfrac12 S(\mathbf k_\alpha-\bm\delta_\alpha)\Big],
\label{eq:bl}
\end{equation}
where $\bm\delta_\alpha$ has length $2\pi/L$ and is perpendicular to the displacement of $\mathbf k_\alpha$ from $(\pi,\pi)$. For a short-ranged $f(\mathbf r)$ the background is smooth in $\mathbf k$, the subtraction removes the $1/L^2$ correction, and $\tilde M^2_{\mathrm{str}}$ approaches the same $m^2$ as $M^2_{\mathrm{str}}$ with a correction proportional to $1/L^4$.
We extrapolate the twist-averaged $M^2_{\mathrm{str}}$ and $\tilde M^2_{\mathrm{str}}$ over $L$
with weighted fits of the forms $a+c/L^2$ and $a+d/L^4$ (Fig.~\ref{fig:orders}a).

These two fits agree, giving the thermodynamic limit of the TABC $m^2$ as $9.24(7)\times10^{-3}$ and $9.38(6)\times10^{-3}$, respectively; extrapolating $M^2_{\mathrm{str}}$ at PBC instead gives $9.33(5)\times10^{-3}$. Adding a $1/L$ term to either fit gives a $1/L$ coefficient consistent with zero, $-1.3(1.0)\times10^{-2}$ for $M^2_{\mathrm{str}}$ and $-0.3(5)\times10^{-2}$ for $\tilde M^2_{\mathrm{str}}$. One would expect that optimizing directly on the $16 \times 16$ lattice would capture additional long-range spin fluctuations, leading to a small decrease in $m^2$.

\subsection{\label{subsec:pairing}Superconducting pairing}

The same tiled states give pair correlations up to $32\times32$, which we use to test for the $d$-wave superconducting order that competes with the stripes~\cite{RendeSBP2026,Chen2026}. We find no long-range pairing on any of the tiled lattices.

At a twist $\bm\theta$ we measure pairing by the $d$-wave pair correlation,
\begin{equation}
\begin{split}
C_p(\mathbf{r};\bm\theta) &= \frac{1}{8}\sum_{\bm\eta,\bm\eta'}h_{\bm\eta}h_{\bm\eta'}\,e^{-2i\bm\theta\cdot\mathbf{R}/L}\\
&\quad\times\Big(\big\langle\hat c^\dagger_{\bm\eta\downarrow}\hat c^\dagger_{\mathbf{0}\uparrow}\hat c_{\mathbf{r}\uparrow}\hat c_{\mathbf{r}+\bm\eta'\downarrow}\big\rangle_{\bm\theta}\\
&\qquad- \big\langle\hat c^\dagger_{\bm\eta\downarrow}\hat c_{\mathbf{r}+\bm\eta'\downarrow}\big\rangle_{\bm\theta}\big\langle\hat c^\dagger_{\mathbf{0}\uparrow}\hat c_{\mathbf{r}\uparrow}\big\rangle_{\bm\theta}\Big),
\end{split}
\label{eq:cp}
\end{equation}
where $\langle\cdot\rangle_{\bm\theta}$ is the expectation value in $\psi_{\bm\theta}$, $\bm\eta$ and $\bm\eta'$ run over the four nearest-neighbor vectors and $h_{\bm\eta}=+1$ ($-1$) on horizontal (vertical) bonds and the second term removes the disconnected contribution. Equation~\eqref{eq:cp} keeps one of the four spin components of the singlet pair correlation~\cite{RendeSBP2026}, normalized so that it has the same long-distance value as the full singlet form~\cite{Chen2026}.

The pair carries charge $2e$, and the phase factor transports it with the link phases of Eq.~\eqref{eq:hamiltonian} along $\mathbf{R}=\mathbf{r}+(\bm\eta'-\bm\eta)/2$, the displacement between the centers of the two bonds. This makes $C_p$ gauge invariant and reduces it to the usual form at $\bm\theta=0$.

A twist acts on a superconductor as a magnetic flux through the torus. The phase of the condensate must wind by an integer multiple $2\pi\ell_a$ around the torus in each direction $a$, while the flux turns the phase of a transported pair by $2\theta_a$. The mismatch drives a supercurrent, and for a condensate whose phase winds uniformly the pair correlation at large separations becomes
\begin{equation}
C_p(\mathbf r;\bm\theta)\to\Delta^2_{\mathrm{SC}}\,e^{2i(\pi\bm\ell-\bm\theta)\cdot\mathbf r/L}.
\label{eq:cp_winding}
\end{equation}
Because $\Delta^2_{\mathrm{SC}}$ is measured at separations proportional to $L$, this phase does not vanish as $L$ grows, and a plain twist average of $C_p$ partly cancels the pair order. We therefore remove the phase at each twist,
\begin{equation}
\Delta_{\mathrm{SC}}^2(\bm\theta)=\frac{1}{N_s}\sum_{\mathbf r\in\mathcal S}\mathrm{Re}\big[e^{2i(\bm\theta-\pi\bm\ell)\cdot\mathbf r/L}\,C_p(\mathbf r;\bm\theta)\big],
\label{eq:delta2}
\end{equation}
where $C_p$ is averaged over the 64 sites of one $8\times8$ cell as the origin $\mathbf 0$, which covers every site of the tiled lattices by their translation invariance, and $\mathcal S$ is the set of $N_s$ separations with $\abs{\mathbf r}$ at least half the largest distance $L/\sqrt2$ on the lattice. We take each $\ell_a$ as the integer nearest $\theta_a/\pi$, the winding with the smallest supercurrent and therefore the lowest energy. At periodic boundaries $\theta_a = 0$ so $\bm\ell=0$, and Eq.~\eqref{eq:delta2} reduces to the standard order parameter, which assumes the same uniform condensate without winding.
We average $\Delta^2_{\mathrm{SC}}(\bm\theta)$ over the favored half of the twist grid, as for $M^2_{\mathrm{str}}$.

We consider this order parameter with both twist averaging, which has previously been used to extract superconducting order parameters~\cite{KarakuzuSekiSorella2018,Xu2024}, and only at periodic boundary conditions. With both methodologies, we find a non-zero order parameter only on the $8\times 8$ lattice, and order parameters consistent with 0 for all tiled lattices. As shown in Fig.~\ref{fig:orders}b, twist averaged, $\Delta^2_{\mathrm{SC}}$ is $5.96(1.30)\times10^{-5}$ on $8\times8$ and $-0.27(1.44)$, $1.27(1.14)$ and $0.98(1.41)\times10^{-5}$ on $16\times16$, $24\times24$ and $32\times32$. At periodic boundaries the $8\times8$ TC-NNBF gives $\Delta^2_{\mathrm{SC}}=1.09(13)\times10^{-4}$, and $-1.21(1.27)$, $-2.36(1.98)$ and $1.05(0.92)\times10^{-5}$ on $16\times16$, $24\times24$ and $32\times32$. Plateaus from the literature, between $10^{-4}$ and $10^{-3}$~\cite{RendeSBP2026,Chen2026}, would be clearly resolved, so the tiled states have no long-range pairing at this level.
If instead of setting $\ell_a$ to minimize the supercurrent and energy, we take $\bm\ell=0$ at every twist the $8\times8$ value falls to $0.97(1.05)\times10^{-5}$, suggesting that the condensate phase of the $8\times8$ TC-NNBF winds with the twist.

These are properties of unprojected determinant states and on $8\times8$ lattices, such states have been seen to carry significantly more pairing after symmetrization~\cite{Viteritti2026, LoehrClark2025}.  We find the same for the $8\times8$ NNBFs trained in this work. As shown in Appendix~\ref{app:sym_order}, a separately trained fixed-twist NNBF at PBC under projection improves in energy and has larger pair correlations, and further training of this NNBF under projection continues to increase pairing. Under projection, the TC-NNBF at periodic boundaries also has a larger superconducting order parameter.  The twist-averaged values are much smaller and do not increase under projection.
We do not currently report projected superconducting pairing correlations (TABC or PBC) on larger lattices because the GPU cost is prohibitively expensive for our current allocation.
Nevertheless, due to the state-of-the-art energies of the unprojected tiled states, they demonstrate that low energies on these lattices do not require long-range pairing, even with TABC and as we approach the thermodynamic limit.

\section{\label{sec:discussion}Discussion}

We have introduced twist-conditioned neural network backflow (TC-NNBF), in which a single NNBF represents the ground state at every boundary twist. Trained on randomly drawn twists, it generalizes to arbitrary twists with accuracy comparable to that of fixed-twist NNBFs trained specifically at each one. Twist-averaged observables converge faster to the thermodynamic limit \cite{Gros1992,LinZongCeperley2001}, but for neural network states they had been prohibitively expensive, because a new network had to be optimized at each twist. A single TC-NNBF instead gives twist-averaged energies and correlation functions, and also resolves the momentum distribution on a grid much finer than that of the lattice.

The TC-NNBF depends smoothly on the twist, and we find it keeps one stripe orientation over the whole torus. Because of this, we introduce a method to construct a TC-NNBF on any $m_xL\times m_yL$ lattice by tiling a TC-NNBF trained only on an $L\times L$ lattice. This requires no additional optimization, and yet the unprojected tiled states reach state-of-the-art energies on all lattice sizes. Since these TC-NNBFs need not be optimized on the larger lattices, this construction further reduces finite-size effects by obtaining observables on larger lattices for a fraction of the GPU time. We measure the stripe and superconducting order parameters of these tiled states with TABC and, extrapolating to the thermodynamic limit, find half-filled stripes with $M^2_{\mathrm{str}}=9.24(7)\times10^{-3}$ and no $d$-wave pairing. This is in contrast with the superconducting order found with BCS backflow~\cite{RendeSBP2026} and demonstrates that low energies on these lattices do not require long-range pairing.

Finally, because it is smooth over the twist torus, a TC-NNBF gives access to quantities beyond twist averages, such as the charge and superfluid stiffnesses, which measure the response of the ground state to the twist \cite{Kohn1964,ScalapinoWhiteZhang1993}, and topological invariants obtained by charge pumping. Previous calculations of these quantities have optimized a separate network at each flux \cite{RothHofstadter2026,ChenChargePumping2026}. With a TC-NNBF, quantities that depend on the twist can be measured after optimizing a single network.

\begin{acknowledgments}
We acknowledge helpful conversations with Z. Liu. The NQS simulations are implemented using internally developed code with JAX \cite{jax}, Flax \cite{flax}, and Optax \cite{optax}. The determinants on the tiled lattices are evaluated with fermix \cite{fermix}, though the optimization used standard JAX determinants, as fermix became available midway through this project. We acknowledge support from the NSF Quantum Leap Challenge Institute for Hybrid Quantum Architectures and Networks. This research used the DeltaAI advanced computing and data resource, which is supported by the National Science Foundation (award OAC 2320345) and the State of Illinois. DeltaAI is a joint effort of the University of Illinois Urbana-Champaign and its National Center for Supercomputing Applications.

\textit{Use of AI tools.} The authors used Claude to help extend the simulation code, run and monitor calculations, and edit the manuscript text. The authors developed the idea, directed the research, and verified any AI-generated results and text. Codex was also used to review the results and note subtleties about the superconducting order parameter under TABC.
The authors take full responsibility for the content.
\end{acknowledgments}

\textit{Note added.} A revised version of Ref.~\cite{Chen2026}, posted in December 2026, reports an additional ansatz applied to this model. This manuscript does not yet discuss those new results.

\appendix
\setcounter{figure}{0}
\setcounter{table}{0}
\renewcommand{\thefigure}{A\arabic{figure}}
\renewcommand{\thetable}{A\arabic{table}}
\def\theHfigure{A\arabic{figure}}
\def\theHtable{A\arabic{table}}

\section{\label{app:architecture}Architecture details}

The full architecture, as described in Sec.~\ref{sec:methods}, consists of an embedding network which maps an input configuration into a hidden representation followed by an orbital network that is conditioned on the twist and outputs the single particle orbitals at each site.

\textit{Embedding network.} The embedding network starts with a linear layer which maps the state of each site, empty, spin up, spin down or doubly occupied, to a learned vector of 144 features. It is followed by sixteen residual blocks, each of which maps the $L_x\times L_y$ grid of features $\mathbf{h}$ to $\mathrm{LN}\big(\mathbf{h}+\mathrm{SiLU}(W*\mathbf{h})\big)$, where $W$ is a $3\times3$ convolutional filter with 144 input and output channels and circular padding and LN is layer normalization over the features of each site. This outputs a hidden representation $\mathbf{h}(\mathbf{n})$ which is $L_x \times L_y \times 144$.

\textit{Orbital network.} The orbital network first acts on the 144 features of each site in the hidden representation as two dense layers of width 256 with SiLU activations, with weights shared between sites. A final linear layer, with its own weights and biases for every site, then maps the 256 features of a site to its two rows of $\Phi$, one for each spin, with separate outputs for the real and imaginary parts.

\textit{Twist conditioning.} The twist $\bm\theta$, in radians, is embedded through two dense layers of width 144 with SiLU activations. After each of the two layers of the orbital network, a dense layer applied to this embedding outputs the 256-channel scale $\bm\gamma_\ell$ and shift $\bm\beta_\ell$. Following the adaLN-Zero initialization of diffusion transformers \cite{DiT}, the weights of these modulation layers are initialized to zero, so that the untrained TC-NNBF ignores the twist and can start from an NNBF optimized at a single twist. Table~\ref{tab:params} lists the number of parameters of each part.

\begin{table}[htbp]
\centering
\setlength{\tabcolsep}{4pt}
\renewcommand{\arraystretch}{1.15}
\footnotesize
\begin{tabular}{@{}l r@{}}
\toprule
Component & Parameters \\
\midrule
Embedding layer & 576 \\
Residual convolutional blocks & 2{,}992{,}896 \\
Orbital network, shared layers & 102{,}912 \\
Orbital network, site-specific final layer & 3{,}684{,}352 \\
Twist embedding & 21{,}312 \\
Modulation layers & 148{,}480 \\
\midrule
Total & 6{,}950{,}528 \\
\bottomrule
\end{tabular}
\caption{Parameters of the $8\times8$ TC-NNBF. }
\label{tab:params}
\end{table}

\section{\label{app:optimization}Optimization details}

\textit{Initialization.} Weights use the default initializations of Flax \cite{flax}, LeCun normal for dense and convolutional kernels and zero biases, except as follows. Each fixed-twist NNBF starts from a single spin-mixing Slater determinant at its own twist, optimized first by VMC with sign gradient descent~\cite{LoehrClark2025, SignSGD} for $50{,}000$ steps at learning rate $3\times10^{-4}$, whose orbitals multiplied by 1000 are written into the biases of the final layer, so that the NNBF starts as this determinant with a small configuration-dependent correction. The TC-NNBF copies the parameters of the fixed-twist NNBF optimized at periodic boundaries and sets the imaginary outputs of the final layer and the modulation layers to zero, so that it starts as that NNBF at every twist.

\textit{Optimization and sampling.} We sample configurations with the Metropolis algorithm, where each proposed move takes one electron to a site not occupied by the same spin. One sweep of a chain consists of $N_e=56$ proposed moves. All NNBFs are optimized with MARCH \cite{TransformerBF} with learning rate $0.05$, diagonal shift $10^{-3}$, momentum $0.95$ and second-moment decay $0.995$, with the norm of each parameter update limited to $0.1$. In training, the real part of the local energy is clipped to five standard deviations about its mean, computed separately in each twist group, before it enters the update. Measured energies are not clipped. The TC-NNBF uses $N_t=32$ twists per step (Sec.~\ref{subsec:training}), redrawn every 500 steps, when the chains are restarted with a burn-in of 16 sweeps. Each twist has $N_c=32$ chains for the first $90{,}000$ steps. The number of chains then increases to $N_c=64$ for the next $5{,}000$ steps and to $N_c=128$ for the last $5{,}000$ steps. One step with $N_c=32$ takes about $4.5$ seconds on one NVIDIA GH200 GPU.

To have a fair comparison, the fixed-twist NNBFs were trained with the same number of steps and total number of chains.
At two of the ten twists, $(\pi/2,\pi)$ and $(0.71\pi,0.88\pi)$, the first fixed-twist run settled into the other stripe orientation and was up to $2.5\times10^{-3}$ higher at the same number of steps (training-window estimate), and we use a second run from a different random seed that has the same orientation as the other eight. An optimization at a fixed twist can therefore settle into the less favorable stripe orientation.

\section{\label{app:checkpoints}Tiled energies during training}

Table~\ref{tab:checkpoints} follows the TC-NNBF of the main text through its last $10{,}000$ training steps. At each checkpoint the $8\times8$ TC-NNBF is tiled to $16\times16$, $24\times24$ and $32\times32$ at periodic boundaries as in Sec.~\ref{subsec:tiling}, with no additional optimization on the larger lattice. The energy of every tiled lattice decreases consistently as the $8\times8$ twist average decreases.%

\begin{table}[htbp]
\centering
\setlength{\tabcolsep}{3pt}
\renewcommand{\arraystretch}{1.15}
\footnotesize
\begin{tabular}{@{}l l l l@{}}
\toprule
Lattice & Steps & $E/N$ & $\sigma^2/N$ \\
\midrule
$8\times8$, TABC & $90{,}000$ & $-0.74698(2)$ & $0.027(1)$ \\
 & $95{,}000$ & $-0.74712(2)$ & $0.025(1)$ \\
 & $100{,}000$ & $-0.74729(2)$ & $0.025(1)$ \\
\midrule
$8\times8$, PBC & $90{,}000$ & $-0.74474(3)$ & $0.031(2)$ \\
 & $95{,}000$ & $-0.74497(3)$ & $0.031(2)$ \\
 & $100{,}000$ & $-0.74514(3)$ & $0.030(1)$ \\
\midrule
$16\times16$ & $90{,}000$ & $-0.74412(4)$ & $0.029(2)$ \\
 & $95{,}000$ & $-0.74432(3)$ & $0.028(1)$ \\
 & $100{,}000$ & $-0.74455(4)$ & $0.027(1)$ \\
\midrule
$24\times24$ & $90{,}000$ & $-0.74509(5)$ & $0.027(2)$ \\
 & $95{,}000$ & $-0.74525(5)$ & $0.031(5)$ \\
 & $100{,}000$ & $-0.74544(4)$ & $0.025(2)$ \\
\midrule
$32\times32$ & $90{,}000$ & $-0.74513(7)$ & $0.029(4)$ \\
 & $95{,}000$ & $-0.74526(6)$ & $0.027(4)$ \\
 & $100{,}000$ & $-0.74543(4)$ & $0.027(3)$ \\
\bottomrule
\end{tabular}
\caption{Energy per site of the $8\times8$ TC-NNBF at three checkpoints of its training and of the lattices tiled from it at periodic boundaries. TABC is the twist average over the full torus on the grid of Sec.~\ref{subsec:ta_observables}, and PBC is the TC-NNBF at $\bm\theta=0$.}
\label{tab:checkpoints}
\end{table}

\section{\label{app:scratch}Training from random parameters}

\begin{figure}[htbp]
    \centering
    \includegraphics[width=\columnwidth]{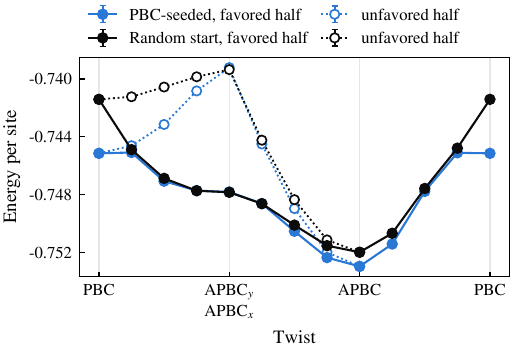}
    \caption{Energy per site around the twist torus of the $8\times8$ TC-NNBF trained from random parameters and of the PBC-seeded TC-NNBF of the main text, each along the edges of its own favored and unfavored halves, as in Fig.~\ref{fig:energypath}.}
    \label{fig:scratch}
\end{figure}

The TC-NNBF of the main text does not start from random parameters but from a fixed-twist NNBF optimized at periodic boundaries (Appendix~\ref{app:optimization}). To test what this seeding contributes, we train a control TC-NNBF from random parameters. It has the same architecture, the same twist distribution with one twist pinned at PBC (Sec.~\ref{subsec:training}) and the same optimizer settings, with $N_c=32$ chains per twist throughout. We train it for $150{,}000$ steps, until it appears the loss has plateaued. This is longer than the $100{,}000$ steps of the seeded TC-NNBF, which come on top of the training of the fixed-twist NNBF at PBC it was seeded from.

After these steps its twist average over the full torus on the Monkhorst--Pack grid is $-0.74684(2)$, still $4.6\times10^{-4}$ above the $-0.74729(2)$ of the seeded TC-NNBF (Table~\ref{tab:boundaries}). Its stripes are rotated by $90^\circ$ relative to those of the seeded TC-NNBF, an equally valid choice, so we compare each twist in each TC-NNBF's favored half (Fig.~\ref{fig:scratch}). The difference is concentrated at the high-symmetry twists. It is largest at PBC, $3.7\times10^{-3}$ ($-0.74141(2)$ against $-0.74514(3)$), next largest near APBC, $0.7$--$1.0\times10^{-3}$, and at most $2\times10^{-4}$ at every other twist on the line from PBC to \APBC{y}.

PBC and APBC are the two twists at which the non-interacting Fermi level of $8\times8$ lies in a partly filled eightfold degenerate shell, and they are where the control TC-NNBF falls furthest behind, even though PBC is one of its training twists at every step. At PBC, the seeded TC-NNBF lies only $3.3\times10^{-4}$ above the fixed-twist NNBF, while the control TC-NNBF lies $4.05\times10^{-3}$ above it. Starting from an NNBF optimized at PBC therefore removes most of the deficit at the hardest twist for the cost of one fixed-twist optimization. This does not cause a noticeable increase in energy at other twists, and in fact also improves the energy at APBC.

\section{\label{app:symmetry_projection}Symmetry projection details}

The projected energies of Table~\ref{tab:benchmark} use the group $G=T_L\times C_{2v}\times S$. Here $T_L$ contains the $L^2$ translations within one $L\times L$ cell, $C_{2v}=\{E,C_2,\sigma_x,\sigma_y\}$ contains the mirrors $x\to-x$ and $y\to-y$ and their product, the rotation by $\pi$, and $S$ is spin inversion, so that $\abs{G}=8L^2=512$ for $L=8$. The group $C_{2v}$ is the part of the point group that maps the stripes onto themselves. Because the tiled state is invariant under translations by $L$ (Sec.~\ref{subsec:tiling_sym}), the translations within one cell project onto every total crystal momentum $\mathbf K$ of the larger lattice with $\mathbf K L\in2\pi\mathbb Z^2$, and those that are also invariant under $C_{2v}$ are $\mathbf K\in\{0,\pi\}^2$. With the four one-dimensional irreducible representations of $C_{2v}$, labeled by the characters $(\pm,\pm)$ of $(\sigma_x,\sigma_y)$, and the two of $S$, this gives 32 sectors $s$ with characters $\chi_s(g)$. The projected amplitude is
\begin{equation}
(P_s\psi)(\mathbf n)=\frac{1}{\abs{G}}\sum_{g\in G}\chi_s(g)^*\,\eta_g(\mathbf n)\,\psi(g\mathbf n),
\label{eq:projection}
\end{equation}
where $\eta_g(\mathbf n)=\pm1$ is the fermionic sign of the permutation of the occupied orbitals under $g$.

Sampling $\abs{P_s\psi}^2$ directly would require all $\abs{G}$ images at every Metropolis step. We avoid this by moving the projector to one side of the expectation value. Because $P_s$ is a Hermitian projector that commutes with $\hat{\mathcal H}$, the energy of the projected state is
\begin{equation}
\begin{split}
E_s&=\frac{\langle P_s\psi|\hat{\mathcal H}|P_s\psi\rangle}{\langle P_s\psi|P_s\psi\rangle}=\frac{\langle P_s\psi|\hat{\mathcal H}|\psi\rangle}{\langle P_s\psi|\psi\rangle}\\
&=\frac{\sum_{\mathbf n}f_s(\mathbf n)\,E_L(\mathbf n)}{\sum_{\mathbf n}f_s(\mathbf n)},
\end{split}
\label{eq:mixed}
\end{equation}
with $f_s(\mathbf n)=(P_s\psi)(\mathbf n)^*\,\psi(\mathbf n)$ and $E_L$ the local energy of the unprojected state.

This is a weighted average of $E_L$, which we evaluate by importance sampling. We draw configurations from a distribution $p(\mathbf n)$ and give each one the weight $w_s=f_s/p$, so that $E_s=\mathrm{Re}\sum w_sE_L/\mathrm{Re}\sum w_s$ over the samples. Drawing from $\abs{\psi}^2$ would give heavy-tailed estimates, because configurations at which $\psi$ is small but $P_s\psi$ is not are rarely visited and have very large weights. We therefore draw from
\begin{equation}
p(\mathbf n)=\frac12\abs{\psi(\mathbf n)}^2+\frac12\,\frac{1}{\abs{G}}\sum_{g\in G}\abs{\psi(g\mathbf n)}^2,
\label{eq:mixture}
\end{equation}
which needs only Markov chains sampled from $\abs{\psi}^2$. At each measurement we use either the configuration $\mathbf n$ of the chain or a random image $g\mathbf n$, with equal probability. The images are evaluated only once per measured configuration, to give $P_s\psi$ and $p$. With this choice the weights stay bounded, with $\abs{w_s}\le1$ for every configuration, so rare configurations no longer carry very large weights.

All 32 sectors come from the same samples, because they differ only in the characters $\chi_s(g)$ of Eq.~\eqref{eq:projection}. The mean of $\mathrm{Re}\,w_s$ estimates the weight $W_s=\langle\psi|P_s|\psi\rangle/\langle\psi|\psi\rangle$ of each sector in the unprojected state. Statistical errors are from a jackknife over chains. The estimator gives the energy of $P_s\psi$ but not its variance, which would require the local energy of the projected state.

\begin{table}[htbp]
\centering
\setlength{\tabcolsep}{3pt}
\renewcommand{\arraystretch}{1.15}
\footnotesize
\begin{tabular}{@{}l l l l l @{}}
\toprule
Lattice & $\mathbf K$ & $(\sigma_x,\sigma_y)$ & $W_s$ & $E_s/N$  \\
\midrule
$8\times8$ & $(0,0)$ & $(+,+)$ & $0.453$ & $-0.74714(3)$ \\
 & $(\pi,0)$ & $(-,+)$ & $0.075$ & $-0.7404(1)$ \\
$16\times16$ & $(0,\pi)$ & $(+,+)$ & $0.079$ & $-0.74508(5)$ \\
 & $(0,\pi)$ & $(+,-)$ & $0.079$ & $-0.74508(5)$ \\
$24\times24$ & $(0,0)$ & $(+,+)$ & $0.181$ & $-0.74581(4)$ \\
 & $(\pi,0)$ & $(-,+)$ & $0.180$ & $-0.74583(4)$ \\
$32\times32$ & $(0,\pi)$ & $(+,+)$ & $0.066$ & $-0.74582(5)$ \\
 & $(\pi,\pi)$ & $(-,+)$ & $0.066$ & $-0.74582(5)$ \\
\bottomrule
\end{tabular}
\caption{The two symmetry sectors of largest weight $W_s$ in the unprojected tiled states at periodic boundaries, from the estimator of Eq.~\eqref{eq:mixed} with the group $T_L\times C_{2v}\times S$. The first row at each size is the energy quoted in Table~\ref{tab:benchmark}.}
\label{tab:sectors}
\end{table}

Table~\ref{tab:sectors} lists the two sectors of largest weight at each size, all even under spin inversion. We quote the sector that is even under both mirrors, chosen before the final runs. On the tiled square lattices and on $32\times16$ it has a partner with the same weight and the same energy within the statistical error, so the choice does not affect these energies in Table~\ref{tab:benchmark}.

\section{\label{app:lanczos}One Lanczos step on the $\bm{16\times16}$ tiled state}

The entry marked Lanczos in Table~\ref{tab:benchmark} is the energy of
\begin{equation}
\psi_\alpha=\bigl[1+\alpha\,(\hat{\mathcal H}-E_{\mathrm{ref}})\bigr]\psi,
\label{eq:lanczos}
\end{equation}
where $\psi$ is the unprojected tiled state on the $16\times16$ lattice at PBC and $\alpha$ is a real parameter~\cite{Sorella2001,QMCtextbook}. This is the first-order expansion of the imaginary-time projector $e^{\alpha(\hat{\mathcal H}-E_{\mathrm{ref}})}$, which takes $\psi$ to the ground state as $\alpha\to-\infty$, so a small negative $\alpha$ is one short step toward the ground state. Here $\hat{\mathcal H}$ is the Hamiltonian of the whole lattice, so $\alpha$ has units of $1/t$, and $E_{\mathrm{ref}}=-190.6122$ is the energy of $\psi$ from an independent run. In the full projector $E_{\mathrm{ref}}$ only changes the normalization of the state. At first order, setting it to the energy of $\psi$ keeps $\alpha(\hat{\mathcal H}-E_{\mathrm{ref}})$ small, so that the expansion holds. The network is not retrained and we apply no symmetry projection.

\begin{figure}[htbp]
    \centering
    \includegraphics[width=\columnwidth]{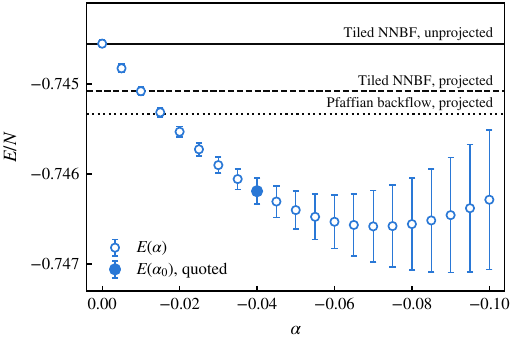}
    \caption{Energy per site of the state $\psi_\alpha$ of Eq.~\eqref{eq:lanczos} against $\alpha$. All points come from one set of samples drawn at $\alpha_0=-0.04$ and reweighted to each $\alpha$. The filled point at $\alpha_0$ is the energy quoted in Table~\ref{tab:benchmark}. Error bars are from a jackknife over chains. Horizontal lines show energies from Table~\ref{tab:benchmark} for comparison.}
    \label{fig:lanczos}
\end{figure}

\begin{figure}[htbp]
    \centering
    \includegraphics[width=\columnwidth]{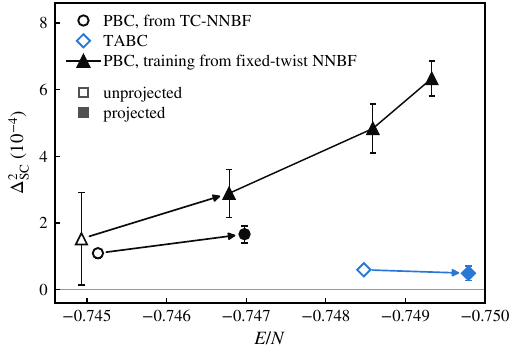}
    \caption{$d$-wave order parameter $\Delta^2_{\mathrm{SC}}$ of Eq.~\eqref{eq:delta2} against the energy per site on $8\times8$. Arrows join each unprojected state to its projection onto translations and spin inversion (only translations for the triangles). Filled triangles follow an NNBF at PBC during training with projection.
    Twist-averaged energies are not directly comparable with energies at PBC (Table~\ref{tab:boundaries}).}
    \label{fig:sym_order}
\end{figure}

Applying $\hat{\mathcal H}$ multiplies each amplitude of $\psi$ by its local energy $E_L$, so the amplitude of the Lanczos state is $\psi_\alpha(\mathbf n)=\psi(\mathbf n)\,[1+\alpha\,(E_L(\mathbf n)-E_{\mathrm{ref}})]$. We measure its energy by importance sampling, as in Appendix~\ref{app:symmetry_projection}, and draw configurations from
\begin{equation}
p(\mathbf n)\propto\abs{\psi(\mathbf n)}^2\Bigl[\abs{1+\alpha_0\,(E_L(\mathbf n)-E_{\mathrm{ref}})}^2+\delta\Bigr].
\label{eq:lanczos_guide}
\end{equation}
Without $\delta$ this is $\abs{\psi_{\alpha_0}}^2$. We use $\delta=0.25$, which ensures that configurations at which $\psi_{\alpha_0}$ vanishes are still visited. Weighting each configuration by $\abs{\psi_\alpha}^2/p$ gives the energy of $\psi_\alpha$, so one set of samples gives every $\alpha$ from $0$ to $-0.1$ in Fig.~\ref{fig:lanczos}.

We fixed $\alpha_0=-0.04$ before the runs and quote $E(\alpha_0)=-0.74619(14)$. The lowest energy on the grid, $-0.74658(40)$ at $\alpha=-0.07$, was selected after sampling and is not quoted. The energy of $\psi_\alpha$ contains the term $\langle\psi|(\hat{\mathcal H}-E_{\mathrm{ref}})^2|\psi\rangle$, which we measure as the average of $\abs{E_L-E_{\mathrm{ref}}}^2$ over $\abs{\psi}^2$. Measuring it by applying $\hat{\mathcal H}$ twice gives $-0.74602(30)$ at $\alpha_0$, the same within the error, with twice the statistical error.

At $\alpha=0$ the reweighted energy is $-0.74455(4)$, equal to the unprojected energy at PBC in Table~\ref{tab:benchmark}. One Lanczos step lowers the energy by $1.6\times10^{-3}$ per site, to below the projected tiled state by $1.1\times10^{-3}$ and below the projected Pfaffian backflow of Ref.~\cite{Chen2026} by $8.6(1.4)\times10^{-4}$.

\section{\label{app:sym_order}Symmetry and the pairing order parameter}

Symmetry projection can change the observables of a variational state as well as its energy~\cite{LoehrClark2025}. On an $8\times8$ lattice, the $d$-wave order parameter of a ViT determinant backflow grows as translations and rotations are restored and its energy falls~\cite{Viteritti2026}. Figure~\ref{fig:sym_order} shows this comparison for our architecture, with $\Delta^2_{\mathrm{SC}}$ of Eq.~\eqref{eq:delta2}.

At PBC, projecting our TC-NNBF onto translations and spin inversion without retraining lowers the energy from $-0.74514(3)$ to $-0.74698(2)$ per site and raises $\Delta^2_{\mathrm{SC}}$ from $1.09(13)\times10^{-4}$ to $1.66(25)\times10^{-4}$. We show an additional NNBF of the same architecture trained at PBC, but without twist conditioning and with real orbitals. This NNBF starts without projection at an energy of $-0.74493(9)$ and $\Delta^2_{\mathrm{SC}}=1.5(1.4)\times10^{-4}$, and its projection onto translations without training has $-0.74679(8)$ and $2.9(7)\times10^{-4}$. Training it with the translations projected lowers the energy to $-0.74859(8)$ after $6.7\times10^3$ steps and to $-0.74933(4)$ after about $2\times10^4$ steps, while $\Delta^2_{\mathrm{SC}}$ grows much further, to $4.8(7)\times10^{-4}$ and $6.3(5)\times10^{-4}$. At PBC, states with lower energy and more symmetry therefore carry more pairing, as found for the ViT determinant~\cite{Viteritti2026}.

Projecting each twist onto translations and spin inversion lowers the twist-averaged energy from $-0.74848(2)$ to $-0.74979(1)$ per site, and $\Delta^2_{\mathrm{SC}}$ stays at $6.0(1.3)\times10^{-5}$ and $4.9(2.2)\times10^{-5}$, below every state at PBC. Projecting the TC-NNBF requires knowing the symmetry sector of lowest energy, which is not uniform across twists. Therefore, when doing this projection, we first find the symmetry sector of lowest energy at each twist, and then measure the energy and the $d$-wave pairing in that sector.

\bibliography{bibliography}

\end{document}